\documentclass[a4paper, USenglish]{article}[12pt]
\usepackage{amsmath,amsthm,amssymb,bm}
\usepackage[margin=2cm]{geometry}
\usepackage{graphicx}
\usepackage{stmaryrd}
\usepackage[dvipsnames]{xcolor}
\usepackage[hypertexnames=false]{hyperref}
\usepackage{xspace}
\usepackage{comment}
\usepackage{mathrsfs}
\usepackage{thm-restate}
\usepackage{multirow}
\usepackage{etoolbox}
\usepackage{tikz}
\usetikzlibrary{positioning,fit,decorations.pathreplacing}
\usetikzlibrary{shapes.geometric}
\usetikzlibrary{decorations.pathmorphing,decorations.shapes}

\theoremstyle{plain}
\newtheorem{theorem}{Theorem}[section]
\newtheorem*{theorem*}{Theorem}
\newtheorem{lemma}[theorem]{Lemma}
\newtheorem{corollary}[theorem]{Corollary}

\theoremstyle{definition}
\newtheorem{definition}[theorem]{Definition}

\newcommand{\id}{\mathrm{id}}

\newcommand{\mat}{\mathrm{M}}

\newcommand{\GL}{\mathrm{GL}}
\newcommand{\N}{\mathbb{N}}

\newcommand{\Q}{\mathbb{Q}}

\newcommand{\spn}{\mathrm{Span}}

\newcommand{\lcm}{\mathrm{lcm}}

\DeclareMathOperator{\End}{End}

\newcommand{\CForward}[0]{C_{\text{fw}}}
\newcommand{\CBackward}[0]{C_{\text{bw}}}
\newcommand{\DeltaFW}[0]{\delta_{\text{fw}}}
\newcommand{\DeltaBW}[0]{\delta_{\text{bw}}}

\newcommand{\pspace}{\textsc{PSpace}\xspace}

\title{Deciding Determinizability and Unambiguizability of\\ $\Q$-Weighted Automata in Polynomial Space}
\author{%
  \begin{tabular}{@{}c@{\qquad\qquad}c@{}}
    Roland Guttenberg & Nathan Lhote \\
    \small University of Warsaw, Poland & \small Aix-Marseille Universit\'e, LIS, France \\[0.6em]
    Mahsa Shirmohammadi & James Worrell \\
    \small CNRS, IRIF, France & \small University of Oxford, UK
  \end{tabular}%
}
\date{December 2026}

\begin{document}

\maketitle

\begin{abstract}
  We give respective polynomial-space algorithms for deciding whether
  a weighted automaton over \(\Q\) admits an equivalent deterministic
  automaton or an equivalent unambiguous automaton.  These algorithms
  are based on new characterizations of determinizable and
  unambiguizable rational series.  We show that a rational series
  \(f:\Sigma^*\to\Q\) is unambiguizable if and only if for all
  $u,v,w\in\Sigma^*$, the unary series \(n\mapsto f(uv^n w)\) is
  unambiguizable or, equivalently, eventually equal to the interleaving of geometric progressions. For determinizability, we place an additional
  requirement that the geometric ratios arising in the above condition be
  independent of the suffix $w$.  Together with P{\'o}lya's univariate
  theorem, the first characterization gives a new proof of Bell and
  Smertnig's result that every P{\'o}lya series over \(\Q\) is
  recognized by an unambiguous automaton. Our variant avoids the use
  of deep finiteness results on solutions of unit equations.  The main
  technical ingredient in our results is a Burnside theorem for
  quotients of matrix semigroups.
\end{abstract}

\paragraph{AI Statement.}
The early stages of this research were done without AI assistance.  In particular,  the overall strategy of proving a Burnside theorem for quotient semigroups and using it to reduce the general case of unambiguizability and determinizability to the unary case is due to the authors.  Executing the proof strategy and preparing the final draft from working notes were done in collaboration with ChatGPT 6.2 Astra, which made several important technical contributions.

\section{Introduction}\label{SectionIntroduction}

A fundamental result in automata theory is that every nondeterministic finite
automaton admits an equivalent deterministic automaton. 
A natural question is to what extent this fact generalizes to
weighted automata over a semiring. Recall that a weighted automaton
associates to each input word the sum of the weights of its accepting runs, where the
weight of a run is the product of its initial weight, its transition weights, and its
final weight. In a deterministic automaton there is at most one initial state
and, for every state and input letter, at most one outgoing transition with nonzero weight.
A weaker restriction is unambiguity, which requires that for each input word there be at most one
accepting run of nonzero weight. In both deterministic and unambiguous weighted
automata, every nonzero value is therefore the weight of a single run.
Over the rationals and over the max-plus semiring, the classes of deterministic,
unambiguous and unrestricted weighted automata form a strict expressiveness
hierarchy~\cite{JeckerMazowieckiPurser2024,KlimannEtAl2004}.

Two natural problems in the theory of weighted automata are to characterize and decide
when a given automaton admits an equivalent deterministic automaton, and when it
admits an equivalent unambiguous one. We refer to these properties as
\emph{determinizability} and \emph{unambiguizability}, respectively. Both
problems have been extensively studied, with the nature and complexity of the
resulting characterizations heavily depending on the underlying semiring. In this
paper we consider weighted automata over the field of rational numbers. For the
corresponding problems on finitely ambiguous automata over the tropical semiring, we refer
to Klimann, Lombardy, Mairesse and Prieur~\cite{KlimannEtAl2004}.
Almagor, Arbel and Sheinvald subsequently proved that
determinizability~\cite{AlmagorArbelSheinvaldSODA2026} and
unambiguizability~\cite{AlmagorArbelSheinvaldICALP2026} are decidable
for arbitrary min-plus automata with integer weights.

\paragraph{Previous work.}
An elegant characterization of unambiguizability over fields has its
origins in a classical theorem of P{\'o}lya~\cite{Polya1921} from 1921. A rational
series \(f\colon\Sigma^*\to\Q\) is called a \emph{P{\'o}lya series} if its nonzero values
lie in a finitely generated multiplicative subgroup of \(\Q^\times\).

It is immediate that every series recognized by an unambiguous weighted automaton is a
P{\'o}lya series, since each nonzero coefficient is a product of nonzero weights
occurring in the automaton. The
converse is considerably less obvious. In the case of a unary alphabet, it follows
from P{\'o}lya's theorem, which asserts that the sequence of coefficients of a
univariate rational P{\'o}lya series is, up to a finite initial segment, an
interleaving of finitely many geometric sequences. The extension of P{\'o}lya's
theorem to rational series in several noncommuting variables was conjectured by
Reutenauer~\cite{Reutenauer1979Polya} and proved some four decades later by Bell and
Smertnig~\cite{BellSmertnig2021}. Their proof combines techniques from automata
theory, algebra and number theory, relying in particular on deep  results
concerning the finiteness of solutions of certain unit equations.

A central ingredient in the work of Bell and Smertnig is the notion of the
\emph{linear hull} of a \(d\)-state weighted automaton, defined as the closure of its set of
reachable row vectors in \(\Q^d\), where the closed sets are the finite unions of vector
subspaces. In addition to its role in the proof of Reutenauer's conjecture, the linear
hull provides a geometric characterization of determinizability. In subsequent work,
Bell and Smertnig~\cite{bell2023computing} established the computability of the linear
hull over number fields, thereby showing that both determinizability and
unambiguizability are decidable. Quantitative bounds on the linear hull were
subsequently obtained by Benalioua, Lhote and Reynier~\cite{BenaliouaLhoteReynier2024}
in the context of minimizing cost register automata, yielding, in particular, a doubly
exponential time bound for deciding both determinizability and unambiguizability over the rationals.

More recently, Jecker, Mazowiecki and Purser~\cite{JeckerMazowieckiPurser2024} showed
that both determinizability and unambiguizability can be decided in polynomial space
for weighted automata of polynomial ambiguity, that is, automata in which the number
of accepting runs on a word is bounded by a polynomial in its length. Their approach
is based on notions of pumpability and blind pumpability, which express constraints on
the behavior of an automaton on families of words obtained by iterating a fixed
infix.
Mazowiecki, Puch and Smertnig~\cite{MazowieckiPuchSmertnig2026}
give a necessary condition on the characteristic roots of the sequences
\(n\mapsto f(uv^nw)\) for a series \(f\) to be recognized by a polynomially
ambiguous automaton. They conjecture that this condition is also sufficient.

In the present paper, building on this distinction between pumpability
and blind pumpability, we characterize determinizability and
unambiguizability by identities on the coefficients of the series.
These characterizations apply to arbitrary weighted automata over the
rationals and yield polynomial-space decision procedures for both
problems. They also give a new proof of Reutenauer’s conjecture over
the rationals that avoids the use of results from Diophantine
geometry, such as the Subspace Theorem and the associated results on
unit equations.

\paragraph{Characterizing unambiguizability.}
Our first main result characterizes unambiguizability for rational
series in several noncommuting variables in terms of rational series
in a single variable.

Given a rational series \(f\colon\Sigma^*\to\Q\) and words \(u,v,w\in\Sigma^*\),
consider the unary rational series given by
\[
n\longmapsto f(uv^nw).
\]
Clearly, if \(f\) is unambiguizable, then so is every unary series
obtained in this manner. We show that, remarkably, the converse also
holds.  Moreover, we show that the unambiguizability of all such unary
series can be expressed by a single polynomial identity on the
coefficients of \(f\). To motivate this identity, observe that
repeatedly traversing a cycle in an unambiguous weighted automaton has
the effect of repeatedly multiplying the value of a word by a fixed
scalar. Accordingly, for a suitable positive integer \(\omega\), one
expects the sequence
\[
n\longmapsto f(uv^{n\omega}w),\qquad n\geq 1,
\]
to be geometric. This behavior is reflected in the identity
\[
f(uv^\omega w)f(uv^{3\omega}w)
=f(uv^{2\omega}w)^2.
\]

The following theorem shows that this identity, when required to hold for all words
\(u,v,w\), completely characterizes unambiguizability. Furthermore, the exponent
\(\omega\) can be chosen uniformly as a function of the dimension of the minimal
weighted automaton recognizing \(f\).

\begin{restatable}{theorem}{TheoremNameUnambiguizable}\label{TheoremUnambiguizable}
Let \(\Sigma\) be finite and let \(f\colon\Sigma^*\to\Q\) be a rational series. The
following are equivalent:
\begin{enumerate}
  \item[\((1)\)] \(f\) is unambiguizable;
  \item[\((2)\)] \(f\) is a P{\'o}lya series;
  \item[\((3)\)] for all \(u,v,w\in\Sigma^*\), the unary series \(n\mapsto f(uv^nw)\)
    is unambiguizable;
  \item[\((4)\)] there exists a positive integer \(\omega\) such that, for all
    \(u,v,w\in\Sigma^*\),
    \[
    f(uv^\omega w)f(uv^{3\omega}w)
    =f(uv^{2\omega}w)^2.
    \]
\end{enumerate}
When these conditions hold and the minimal weighted automaton recognizing \(f\) has \(d\) states, one can
take \(\omega=(2d^2)!\) in (4).
\end{restatable}

The theorem asserts, in particular, that the
existence of individual unambiguous realizations for the various unary series in Item~(3) guarantees the
existence of a single unambiguous realization of \(f\).
Reutenauer~\cite{Reutenauer1977Finitude} proved
an analogous result for finite image. A rational series \(f\) has finite image
if and only if \(n\mapsto f(uv^nw)\) has finite image for every
\(u,v,w\in\Sigma^*\).
The implication \((3)\Rightarrow(1)\) in Theorem~\ref{TheoremUnambiguizable}
reduces the noncommutative
P{\'o}lya theorem to its classical univariate counterpart. Indeed, if \(f\) is a
P{\'o}lya series, then so is every unary series \(n\mapsto f(uv^nw)\). By P{\'o}lya's
theorem, each of these unary series is unambiguizable, so \(f\) is unambiguizable
as well. In this way we recover the equivalence of (1) and
\((2)\), established by Bell and Smertnig~\cite{BellSmertnig2021}, without appealing
to the theory of unit equations.

\paragraph{Characterizing determinizability.}
For unary weighted automata over \(\Q\),
Kostol{\'a}nyi~\cite{Kostolanyi2022} characterized determinizability
in terms of the characteristic polynomial of a minimal representation. His
criterion can be checked using polynomially many arithmetic operations over \(\Q\).
The distinction between determinism and unambiguity manifests itself in the dependence
of the multiplicative effect of pumping an infix on the suffix of the input word. In
an unambiguous automaton, the unique accepting run on an accepted word can depend on the entire
word. In particular, the cycle traversed upon iterating an infix \(v\) may depend on
the suffix \(w\). In a deterministic automaton, by contrast, the run on a prefix is
independent of how the input word is subsequently extended. Consequently, once the
iteration of \(v\) has reached a cycle, its multiplicative effect must be independent
of the suffix.

\begin{samepage}
This distinction is captured by an identity comparing the values of the series in two
different right contexts.

\begin{restatable}{theorem}{TheoremNameDeterminizable}\label{TheoremDeterminizable}
Let \(\Sigma\) be finite and let \(f\colon\Sigma^*\to\Q\) be a rational series. The
following are equivalent:
\begin{enumerate}
  \item[\((1)\)] \(f\) is determinizable;
  \item[\((2)\)] there exists a positive integer \(\omega\) such that, for all
    \(u,v,w,w'\in\Sigma^*\),
    \[
    f(uv^\omega w)f(uv^{2\omega}w')
    =f(uv^{2\omega}w)f(uv^\omega w').
    \]
\end{enumerate}
When these conditions hold and the minimal weighted automaton recognizing \(f\) has \(d\) states, one can
take \(\omega=(2d^2)!\) in (2).
\end{restatable}
\end{samepage}

Note that the identity in Theorem~\ref{TheoremUnambiguizable} is obtained from that in
Theorem~\ref{TheoremDeterminizable} by substituting \(v^\omega w\) for \(w'\), reflecting the fact
that determinizability implies unambiguizability.

To illustrate the necessity of considering different right contexts in
Theorem~\ref{TheoremDeterminizable}, consider the series over the alphabet \(\{a,b\}\)
given, for nonempty words, by
\[
f(w)=
\begin{cases}
2^{|w|} & \text{if }w\text{ ends in }a,\\
3^{|w|} & \text{if }w\text{ ends in }b,
\end{cases}
\]
and \(f(\varepsilon)=1\). On a nonempty word, an unambiguous automaton can guess the last letter,
use the corresponding weight on each transition and check the guess at the end.
A separate state accepts only the empty word, with weight \(1\).
Moreover, for every choice of words \(u,v,w\), the sequence \(n\mapsto f(uv^nw)\) is
geometric from its second term onward, and hence admits a deterministic unary
realization. Nevertheless, \(f\) itself is not determinizable. Indeed, the
multiplicative effect of iterating an infix depends on the last letter of the input
word. Taking \(u=\varepsilon\), \(v=a\) and the suffixes \(w=a\), \(w'=b\)
gives respective ratios \(2^\omega\) and \(3^\omega\), so the identity in
Theorem~\ref{TheoremDeterminizable} fails for every positive integer \(\omega\).

Thus, in contrast to unambiguizability, determinizability cannot be characterized by
considering the individual unary restrictions of a series in
isolation. It is also
necessary to impose a compatibility condition on the geometric behavior of these
restrictions. Theorems~\ref{TheoremUnambiguizable} and~\ref{TheoremDeterminizable}
show that this compatibility can be expressed by an identity of comparable simplicity
to that characterizing unambiguizability.

\paragraph{Eigenpairs.}
The proofs of our characterization theorems are based on two key algebraic
developments. The first concerns a generalization of
the notion of an eigenvector, which we call an \emph{eigenpair}.

Given a matrix \(A\in\mat_d(\Q)\), a row vector \(x\in\Q^d\) and a column
vector \(y\in\Q^d\), we say that \((x,y)\) is
an \emph{eigenpair} of \(A\) if the sequence
\[
n\longmapsto x A^{n+1}y
\]
is geometric. Clearly, if \(x\) is a left eigenvector of \(A\), then \((x,y)\) is
an eigenpair of \(A\) for every column vector \(y\in\Q^d\). The notion of an eigenpair is more
general in that it allows the geometric behavior of the iterates of a matrix to
depend on both the vector to which the matrix is applied and the vector against which
the result is evaluated.

This notion is naturally suggested by the semantics of weighted automata. Indeed,
given a linear representation \((\alpha,\Sigma,\mu,\beta)\) of a rational series
\(f\), we have
\[
f(uv^nw)
=\alpha^\top\mu(u)\mu(v)^n\mu(w)\beta.
\]
Thus \(n\mapsto f(uv^{n+1}w)\), for \(n\ge0\), is geometric precisely when
\((\alpha^\top\mu(u),\mu(w)\beta)\) is an eigenpair of \(\mu(v)\).

The distinction between the identities in Theorems~\ref{TheoremUnambiguizable}
and~\ref{TheoremDeterminizable} is reflected in the distinction between eigenpairs and
eigenvectors. Whereas the identity characterizing unambiguizability gives rise to
eigenpairs consisting of a reachable row vector in \(\Q^d\) and a co-reachable column vector in \(\Q^d\), the identity
characterizing determinizability gives a common ratio independently
of the choice of the co-reachable vector.

\paragraph{Burnside theorems for quotients of matrix semigroups.}
Our second algebraic contribution concerns a variant of the Burnside problem for
matrix semigroups. Recall the classical theorem of McNaughton and Zalcstein~\cite{mcnaughton1975burnside}, which
asserts that a finitely generated torsion matrix semigroup is finite. Here a semigroup
is said to be torsion if each of its elements has only finitely many distinct positive powers.
The question of when analogous finiteness results hold for quotients of matrix
semigroups has recently been investigated in~\cite{OurBurnside2026}. 

In the context of determinization and unambiguization of weighted automata,
it is not literal finiteness of the transition monoid
that is of interest. Indeed, even a deterministic weighted automaton with a
single state can have an infinite transition monoid. Rather, we define a congruence that factors out 
multiplicative information that can be recorded in the weights of transitions, while
keeping the information that must be stored in the finite control of the
automaton.  We then consider finiteness of the quotient.

To this end,
consider the transition semigroup \(S\) of a \(d\)-state weighted automaton over the rationals.
We decompose the linear closure of its reachable row vectors in \(\Q^d\) as a union
\(\bigcup_{i=1}^{r}U_i\) of its maximal linear subspaces. We likewise decompose
the linear closure of its co-reachable column vectors in \(\Q^d\) as a union
\(\bigcup_{j=1}^{t}W_j\) of its maximal linear subspaces.
For matrices \(A,B\in S\), we define \(A\sim B\) if, for every pair of components
\(U_i,W_j\), the respective bilinear forms on \(U_i\times W_j\)
associated with \(A\) and \(B\) coincide up to multiplication by a nonzero scalar. 

We show that this equivalence relation is a semigroup congruence and establish a
Burnside-type theorem for the resulting quotient: under the hypotheses of
Section~\ref{SectionQuotientProblems}, the quotient \(S/{\sim}\) is finite if and only
if it is torsion.
The proof builds on a recent result of Guttenberg, Lhote, Shirmohammadi and
Worrell~\cite{OurBurnside2026}, which reduces the finiteness of a quotient of a matrix
semigroup to a uniform bound on the sizes of the quotient images of its stable
subsemigroups. By constructing suitable linear representations of the relevant
quotients, we obtain such a bound from classical results on torsion subgroups of
rational matrix groups.

In particular, the Burnside-type theorem underlies the implication
\((3)\Rightarrow(1)\) in Theorem~\ref{TheoremUnambiguizable}, proved via the identity in~(4).
Starting with either of the identities in Theorems~\ref{TheoremUnambiguizable}
and~\ref{TheoremDeterminizable}, we use the properties of eigenpairs to establish that
the corresponding quotient of the transition monoid is torsion. Our Burnside-type
theorem then implies that the quotient is finite. Finally, we exploit this finiteness
to construct an equivalent weighted automaton, with the equivalence classes of \(\sim\) providing
the finite-state information and the proportionality factors providing the transition
weights.

In the case of unambiguizability, the automaton construction combines a
deterministic computation on prefixes with a co-deterministic
computation on suffixes. The latter determines which of the
proportionality factors is relevant at each stage of the
computation. In the case of determinizability, the additional
compatibility between right contexts ensures that the backward
computation is unnecessary. 

\paragraph{Algorithmic consequences.}
A notable feature of our characterizations is that they involve identities on the
coefficients of the series, rather than structural conditions on an equivalent
automaton or geometric conditions on its linear hull. This makes the characterizations
particularly amenable to algorithmic treatment.

In particular, the uniform exponent \(\omega=(2d^2)!\) has a binary representation of
length polynomial in \(d\). Although the identities quantify over arbitrary words, we
show, using a linear-algebraic argument, that whenever one of the identities fails, it
fails on a tuple of words of at most exponential length. Such words can be guessed
letter by letter, and the resulting expressions can be evaluated using modular
arithmetic, all within polynomial space. We thereby obtain the following result.

\begin{corollary}\label{CorollaryPSPACEAlgorithms}
Determinizability and unambiguizability of weighted automata over the rational numbers
are decidable in \textnormal{\pspace}.
\end{corollary}

This extends the polynomial-space upper bounds of Jecker, Mazowiecki
and Purser~\cite{JeckerMazowieckiPurser2024} from polynomially
ambiguous to arbitrary weighted automata. In particular, our decision
procedures do not require computation of the linear hulls or of the
finite semigroup quotients used in establishing the characterizations.

\paragraph{Structure of the paper.}
Section~\ref{SectionPreliminaries} introduces the necessary preliminaries. In
Section~\ref{SectionBilinearTopologyAndBurnside} we develop the notion of an eigenpair
and establish its basic properties. Section~\ref{SectionQuotientProblems} is devoted
to our Burnside-type theorem for quotients of matrix semigroups. We apply these
algebraic results in Sections~\ref{SectionUnambiguizability}
and~\ref{SectionDeterminizability} to prove Theorems~\ref{TheoremUnambiguizable}
and~\ref{TheoremDeterminizable}, respectively. Finally, in
Section~\ref{SectionPSPACEAlgorithms} we establish the polynomial-space upper bounds
of Corollary~\ref{CorollaryPSPACEAlgorithms}.

\section{Preliminaries}\label{SectionPreliminaries}
Write \([r]=\{1,\ldots,r\}\) and \(\N=\{0,1,2,\ldots\}\). All
vector spaces are over \(\Q\) unless indicated otherwise. We write
\(\mat_d(\Q)\) for the algebra of \(d\times d\) rational matrices.

\paragraph{Weighted automata and rational series.}
A \(d\)-state weighted automaton
\(\mathcal A=(\alpha,\Sigma,\mu,\beta)\) over a finite alphabet
\(\Sigma\) has initial row vector \(\alpha^\top\in\Q^d\), final column
vector \(\beta\in\Q^d\), and transition matrix \(\mu(a)\in\mat_d(\Q)\) for
each letter \(a\).  The map \(\mu\) extends to a monoid morphism 
\(\mu:\Sigma^*\to\mat_d(\Q)\) by setting \(\mu(\varepsilon)=I_d\) and
\(\mu(wa)=\mu(w)\mu(a)\).  The automaton recognizes the series
\(f:\Sigma^*\to \Q\) defined by \(f(w)=\alpha^\top\mu(w)\beta\).  Two
automata are \emph{equivalent} when they recognize the same series.
The series admitting such a linear representation are precisely the
rational series~\cite[Sections~1.5--1.7]{BerstelR10}.
A \emph{P{\'o}lya series} is a rational series whose nonzero values lie in a
finitely generated multiplicative subgroup of \(\Q^\times\).

Nonzero entries of the initial and final vectors designate the initial
and final states of $\mathcal A$. There is an \(a\)-transition from \(i\) to \(j\) when
\(\mu(a)_{ij}\ne0\). A run is accepting if it starts in an initial state
and ends in a final state. The automaton is \emph{unambiguous} if every
word has at most one accepting run. It is \emph{deterministic} if there
is at most one initial state and each state has at most one outgoing
transition on each letter. A series is \emph{unambiguizable} or
\emph{determinizable} if it has a representation of the corresponding
kind.

Let \(M=\mu(\Sigma^*)\) be the transition monoid. The set of
\emph{reachable row vectors} in \(\Q^d\) is \(\alpha^\top M\), and the set of
\emph{co-reachable column vectors} in \(\Q^d\) is \(M\beta\). A
representation has minimal dimension precisely when each of these sets spans
\(\Q^d\). Two minimal representations
of a series differ only by a change of basis~\cite[Section~2.2]{BerstelR10}.
For fixed \(u,v,w\in\Sigma^*\), the notation \(f|_{uv^*w}\) denotes the
sequence \(n\mapsto f(uv^nw)\).

\paragraph{Linear hulls.}
In the \emph{linear Zariski topology} on a finite-dimensional vector
space, the closed sets are the finite unions of linear subspaces.
This topology is Noetherian, and the irreducible
components of a closed set over \(\Q\) are its maximal linear subspaces.
Every closed set is the union of its finitely many components. We write
\(\mathrm{LC}(X)\) for the closure of \(X\) in this
topology~\cite[Lemmas~3.2, 3.4 and~3.5]{BellSmertnig2021}.

The \emph{left linear hull} of \(\mathcal A\) is the closure of its reachable
row vectors in \(\Q^d\)~\cite[Definition~3.6]{BellSmertnig2021}. Dually, its
\emph{right linear hull} is the closure of its co-reachable column vectors in \(\Q^d\). We denote their
decompositions into irreducible components by
\[
  \CForward=\mathrm{LC}(\alpha^\top M)=\bigcup_{i=1}^r U_i,
  \qquad
  \CBackward=\mathrm{LC}(M\beta)=\bigcup_{j=1}^t W_j .
\]

\begin{lemma}[{\cite[Lemma~3.4]{BellSmertnig2021}}]
\label{LemmaVectorSpaceIrreducible}
If a rational vector subspace \(V\) is contained in a finite union
\(V_1\cup\cdots\cup V_r\) of subspaces, then \(V\subseteq V_i\) for
some \(i\in[r]\).
\end{lemma}

Linear maps are continuous in this topology. Since the reachable row vectors in \(\Q^d\)
are closed under right multiplication by \(A\in M\), we have
\(\CForward A\subseteq\CForward\). Similarly,
\(A\CBackward\subseteq\CBackward\). Lemma~\ref{LemmaVectorSpaceIrreducible}
therefore gives, for each \(i,j\) and \(A\), indices \(i',j'\) such that
\(U_iA\subseteq U_{i'}\) and \(AW_j\subseteq W_{j'}\).

\paragraph{Matrix semigroups.}
For a set \(X\) of matrices, \(\langle X\rangle\) denotes the semigroup
of nonempty products of elements of \(X\). A semigroup is \emph{torsion}
if each element has only finitely many distinct positive powers. An
element \(e\) is \emph{idempotent} if \(e^2=e\). A \emph{congruence}
on a semigroup \(S\) is an equivalence relation \(\sim\) compatible with left
and right multiplication, so multiplication induces a product on
\(S/{\sim}\). For a homomorphism \(\varphi:S\to T\), its kernel
congruence identifies \(a,b\) exactly when \(\varphi(a)=\varphi(b)\).

Following~\cite{OurBurnside2026}, a matrix semigroup is \emph{stable}
if its elements have a common image \(I\) and a common kernel \(K\)
with \(\Q^d=I\oplus K\). Restriction to \(I\) embeds such a semigroup
in \(\mathrm{GL}(I)\).

A finitely generated torsion matrix semigroup over \(\Q\) is finite
by the theorem of McNaughton and Zalcstein~\cite{mcnaughton1975burnside}.
For a finite subgroup of \(\mathrm{GL}_s(\Q)\), its order divides
\((2s)!\)~\cite[p.~115:2]{Bumpus20}. It follows that every torsion
subsemigroup of \(\mathrm{GL}_s(\Q)\) has at most \((2s)!\) elements.
Indeed, each nonempty finite subset generates a finite semigroup by the
McNaughton--Zalcstein theorem. This semigroup is a group since the inverse of
each element is a positive power of that element. Thus every finite subset
has at most \((2s)!\) elements.

\paragraph{Linear recurrence sequences.}
A sequence \(a=(a_n)_{n\ge0}\) of rational numbers is a \emph{linear recurrence sequence} (LRS)
if it satisfies a recurrence of order \(d\ge1\) of the form
\[
    a_{n+d}=c_{d-1} a_{n+d-1}+\cdots + c_0 a_n \qquad(n\ge0),
\]
where \(c_0,\ldots,c_{d-1}\in\Q\).  The \emph{characteristic
  polynomial} of the above recurrence is
\(p(T)=T^d-\sum_{j=0}^{d-1}c_jT^j\).
The characteristic polynomial \(p_a\) of a nonzero LRS \(a\) is the characteristic
polynomial of its least-order recurrence. For the zero sequence we set \(p_a=1\).
The roots of \(p_a\) are the \emph{characteristic roots} of \(a\).
As the monic generator of the ideal of polynomials annihilating \(a\),
\(p_a\) divides every such polynomial~\cite[Section~6.1]{BerstelR10}.

We call \(a\) \emph{strict} if zero is not a characteristic root, and \emph{nondegenerate} if no quotient
of two distinct nonzero characteristic roots is a root of unity.
If \(a\) satisfies a recurrence of order \(d\), then the tail sequence
\((a_{n+d})_{n\ge0}\) is strict. Indeed, write the recurrence polynomial as
\(T^s q(T)\) with \(q(0)\ne0\). Then \(q\) annihilates \((a_{n+s})_{n\ge0}\)
and hence also \((a_{n+d})_{n\ge0}\), since \(s\le d\). Strictness follows from
the nonzero constant term of \(q\)~\cite[Section~6.1]{BerstelR10}.

\begin{samepage}
\begin{lemma}[{\cite[Theorem~4.1.1]{StanleyEC1}, \cite[Section~6.2, Theorem~2.1 and Corollary~2.2(ii)]{BerstelR10}}]
\label{LemmaExponentialPolynomialIsUnique}
A strict LRS \(a=(a_n)_{n\ge0}\) of rational numbers admits an exponential-polynomial expression
\[
    a_n=\sum_{i=1}^r P_i(n)\lambda_i^n\qquad(n\ge0),
\]
where the \(\lambda_i\) are its distinct nonzero characteristic roots and the
\(P_i\) are nonzero polynomials with algebraic coefficients. If two sums with distinct
nonzero bases and nonzero coefficient polynomials agree for all but finitely many  \(n\), then their closed forms coincide.
\end{lemma}
\end{samepage}

For \(A\in\mat_d(\Q)\) and \(x,y\in\Q^d\), the Cayley--Hamilton
theorem gives a recurrence for \(a_n=x^\top A^n y\) with polynomial
\(\chi_A\), the characteristic polynomial of \(A\).  Thus \(p_a\mid\chi_A\), so every characteristic root of \(a\) is
an eigenvalue of \(A\). In particular, if a \(d\)-state weighted
automaton \((\alpha,\Sigma,\mu,\beta)\) recognizes \(f\), then
\(n\mapsto f(uv^nw)\) satisfies a recurrence of order at most \(d\)
for all \(u,v,w\in\Sigma^*\), by taking \(A=\mu(v)\).  Conversely, the
companion matrix of a recurrence and the initial values give a unary
weighted automaton for every LRS.

An LRS can be decomposed effectively into an interleaving of nondegenerate
sequences~\cite[Section~1]{Dubickas2012}. We include a proof of the uniform choice
of step and starting index used here.

\begin{lemma}\label{LemmaOmegathPowerImpliesNonDegenerate}
Let \(a=(a_n)_{n\ge0}\) be a rational LRS satisfying a recurrence of order at most
\(d\), where \(d\ge1\). For every positive multiple \(\omega\) of \(\omega_d:=(2d^2)!\),
the sequence \((a_{(n+1)\omega})_{n\ge0}\) is strict and nondegenerate.
\end{lemma}
\begin{proof}
Applying Lemma~\ref{LemmaExponentialPolynomialIsUnique} to the strict \(d\)-tail,
we may write \(a_j=\sum_{i=1}^r P_i(j)\lambda_i^j\) for \(j\ge d\).
Each \(\lambda_i\) is a root of \(p_a\), since \(p_a\) also annihilates the tail.
As \(\omega\ge d\), substitution gives
\[
    a_{(n+1)\omega}
    =\sum_{i=1}^r \lambda_i^\omega P_i((n+1)\omega)
      (\lambda_i^\omega)^n\qquad(n\ge0).
\]
Simplify the expression by collecting summands with equal bases  \(\lambda_i^\omega\).
All remaining bases are nonzero, so the exponential-polynomial characterization
in~\cite[Section~6.2]{BerstelR10} shows that the sampled sequence is strict
and has precisely these characteristic roots.

Suppose that \(\lambda_i^\omega/\lambda_\ell^\omega\) is a root of unity for some \(i,\ell\in[r]\).
Then \(\lambda_i/\lambda_\ell\) is a root of unity as well. If its order is \(m\), then
\[
    \varphi(m)=[\Q(\lambda_i/\lambda_\ell):\Q]\le[\Q(\lambda_i,\lambda_\ell):\Q]\le d^2,
\]
where \(\varphi\) is Euler's totient function and the last inequality uses \(\deg p_a\le d\).
For every prime power \(p^e\) exactly dividing \(m\), we have
\(p^e\le2\varphi(p^e)\le2\varphi(m)\le2d^2\).
Hence \(m\mid(2d^2)!\mid\omega\), so \(\lambda_i^\omega=\lambda_\ell^\omega\).
This proves nondegeneracy.
\end{proof}

A rational sequence \((b_n)_{n\ge0}\) is \emph{geometric} if there exists \(c\in\Q\)
such that \(b_{n+1}=c\,b_n\) for every \(n\ge0\).

\begin{lemma}\label{LemmaSubSequenceGeometricImpliesGeometric}
Suppose that \((b_n)_{n\ge0}\) is a strict, nondegenerate rational LRS. If
\((b_{h+kn})_{n\ge0}\) is geometric for some integers \(h\ge0\) and \(k\ge1\),
then \((b_n)_{n\ge0}\) is geometric.
\end{lemma}
\begin{proof}
Write \(b_n=\sum_{i=1}^r P_i(n)\lambda_i^n\) in exponential-polynomial form.
On the given progression this becomes
\[
    b_{h+kn}=\sum_{i=1}^r \lambda_i^h P_i(h+kn)(\lambda_i^k)^n .
\]
The bases \(\lambda_i^k\) are distinct by nondegeneracy, and the corresponding
coefficient polynomials have degrees \(\deg P_i\). If the progression is eventually zero,
its expansion agrees with the empty sum on a tail. By the uniqueness assertion of
Lemma~\ref{LemmaExponentialPolynomialIsUnique}, \(r=0\), so \(b_n=0\) for every \(n\).
Otherwise the geometric progression has a single nonzero base and a constant coefficient.
The same uniqueness assertion gives \(r=1\) and \(\deg P_1=0\). Hence \(b_n=b_0\lambda_1^n\)
with \(\lambda_1=b_1/b_0\in\Q\).
\end{proof}

\section{Eigenpairs} \label{SectionBilinearTopologyAndBurnside}
In this section we introduce the notion of \emph{eigenpair}.  This is related to the geometric
recurrences that occur in the pumpability condition of Jecker, Mazowiecki
and Purser~\cite[Definition~3.2]{JeckerMazowieckiPurser2024}.

\begin{definition}
    Let \(a\in\mat_d(\Q)\), let \(u\) be a row vector in \(\Q^d\),
    \(w\) a column vector in \(\Q^d\), and let \(\lambda\in\Q\).
    Then \((u,w)\) is an \emph{eigenpair} of \(a\) with ratio \(\lambda\) if
    \(n\mapsto ua^{n+1}w\) is geometric with ratio \(\lambda\), that is,
    \(ua^{n+2}w=\lambda ua^{n+1}w\) for every \(n\ge0\).
    We write \(\mathrm{EP}(a,\lambda)\) for the set of eigenpairs with
    ratio \(\lambda\) and
    \(\mathrm{EP}(a)\) for \(\bigcup_{\lambda\in\Q} \mathrm{EP}(a,\lambda)\).
\end{definition}

If the sequence \((ua^{n+1}w)_{n\ge0}\) is identically zero, then \((u,w)\) is an
eigenpair for every ratio. If the sequence has a nonzero first term and
all later terms zero, then \((u,w)\) is an eigenpair for the zero ratio
only.

\begin{lemma}\label{LemmaEigenpairForcesEigenvalue}
    Put \(\Lambda(a)=\{0\}\cup\{\lambda\in\Q:\lambda\text{ is an eigenvalue of }a\}\).
    If $\lambda\in\Q$ is the ratio of some eigenpair, then $\lambda \in \Lambda(a)$.  Hence
    $\mathrm{EP}(a)=\bigcup_{\lambda\in\Lambda(a)}\mathrm{EP}(a,\lambda)$.
\end{lemma}
\begin{proof}
    If \((u,w)\in\mathrm{EP}(a,\lambda)\), then \(ua^{n+1}w=\lambda^n uaw\)
    for \(n\ge0\). Let \(\chi_a\) denote the characteristic polynomial of \(a\).
    The Cayley--Hamilton theorem gives \(0=ua\chi_a(a)w=\chi_a(\lambda)uaw\).
    Thus either \(\lambda\) is an eigenvalue or the sequence is identically zero,
    in which case we can take ratio zero.
\end{proof}

If \(u\in \Q^d\) is a left eigenvector of \(a\), then \((u,w)\) is an
eigenpair for every column vector \(w\in\Q^d\). We shall use the following converse.

\begin{lemma}\label{LemmaEigenvectorCharacterizationUsingEigenpairs}
    The inclusion \(\{u\}\times\Q^d\subseteq\mathrm{EP}(a)\) holds if and only if
    \(ua=0\) or \(ua\) is a left eigenvector of \(a\).
\end{lemma}
\begin{proof}
    If \(ua^2=\lambda ua\), then \(ua^{n+1}w=\lambda^n uaw\) for every \(w\).  This establishes the \emph{if} direction, above.
    Conversely, by Lemma~\ref{LemmaEigenpairForcesEigenvalue}, \(\Q^d\) is covered by
    the finitely many subspaces
    \[
        \{w:(ua^{n+2}-\lambda ua^{n+1})w=0\text{ for all }n\ge0\},
        \qquad \lambda\in\Lambda(a).
    \]
    By Lemma~\ref{LemmaVectorSpaceIrreducible}, one of these subspaces equals \(\Q^d\).
    Taking \(n=0\) gives \(ua^2=\lambda ua\), whence either $ua=0$ or $ua$ is a left eigenvector of $a$.
\end{proof}

We next show that the same argument gives a common ratio on a product of subspaces.

\begin{lemma}\label{LemmaVectorSpaceTrick}
    Let \(U\) be a row subspace of \(\Q^d\) and \(W\) a column subspace of \(\Q^d\)
    with \(U\times W\subseteq\mathrm{EP}(a)\).
    Then \(U\times W\subseteq\mathrm{EP}(a,\lambda)\) for some \(\lambda\in\Lambda(a)\).
\end{lemma}
\begin{proof}
    For fixed \(u\in U\), the subspaces in the preceding proof cover \(W\).
    Hence \(\{u\}\times W\subseteq\mathrm{EP}(a,\lambda)\) for some \(\lambda\in\Lambda(a)\).
    For each such \(\lambda\), the set of \(u\) satisfying this inclusion is a row subspace of \(\Q^d\),
    defined by \(u(a^{n+2}-\lambda a^{n+1})w=0\) for all \(n\ge0\) and \(w\in W\).
    These finitely many subspaces cover \(U\), so one contains \(U\).
\end{proof}

\begin{lemma}\label{LemmaUpdateProductToLinearClosure}
    Let \(Y\) be a set of row vectors in \(\Q^d\) and \(Z\) a set of column vectors in \(\Q^d\)
    with \(Y\times Z\subseteq\mathrm{EP}(a)\).
    Then \(\mathrm{LC}(Y)\times\mathrm{LC}(Z)\subseteq\mathrm{EP}(a)\).
\end{lemma}
\begin{proof}
    For fixed \(w\in Z\), the set of \(u\) with \((u,w)\in\mathrm{EP}(a)\)
    is a finite union of subspaces by Lemma~\ref{LemmaEigenpairForcesEigenvalue}
    and the defining equations. It is closed and contains \(Y\), so it contains
    \(\mathrm{LC}(Y)\). Fixing \(u\in\mathrm{LC}(Y)\) and applying the same argument
    to the column vectors in \(\Q^d\) gives the result.
\end{proof}

Finally, eigenpairs can be characterized by polynomial equations.

\begin{lemma}\label{LemmaGeometricSequenceViaFunctionalEquation}
    A pair \((u,w)\) is an eigenpair of \(a\) if and only if for all \(n\ge0\)
    \[
      (ua^{n+1}w)(ua^{n+3}w)=(ua^{n+2}w)^2.
    \]
\end{lemma}
\begin{proof}
    Write \(b_n=ua^{n+1}w\). Every geometric sequence 
   \((b_n)_{n\geq 0}\) satisfies \(b_n b_{n+2}=b_{n+1}^2\).
    Conversely, if \(b_0,b_1\ne0\), the equations give \(b_n\ne0\) by induction
    and \(b_{n+2}/b_{n+1}=b_{n+1}/b_n\) for all \(n\).  This shows that \((b_n)_{n\geq 0}\) is geometric.
    If \(b_0=0\), all subsequent terms vanish. If \(b_1=0\), all terms from \(b_1\)
    onward vanish. In both cases the sequence has ratio zero.
\end{proof}

\section{Finite Quotient Semigroups} \label{SectionQuotientProblems} \label{SectionDoubleAction}

In this section we introduce a class of congruences on finitely generated rational matrix semigroups and prove that the corresponding quotient is torsion if and only if it is finite.

\subsection{The congruence and the finite-quotient theorem}

Let \(\CForward=\bigcup_{i=1}^r U_i\) be a union of row subspaces of
\(\Q^d\) and \(\CBackward=\bigcup_{j=1}^t W_j\) a union of column
subspaces of \(\Q^d\), with \(r,t\ge1\).  Let
\(X\subseteq\mat_d(\Q)\) be finite and assume that
\(\CForward a\subseteq\CForward\) and
\(a\CBackward\subseteq\CBackward\) for all \(a\in X\).  In particular, \(\CForward\) and
\(\CBackward \) could be the respective left and right linear hulls of
a weighted automaton with set of transition matrices $X$.  We assume that \(\CForward\) and
\(\CBackward \) both span their respective ambient spaces, which is the case for
the left and right linear hulls of a minimal automaton.

For \(A\in\mat_d(\Q)\) and \(i\in[r]\), \(j\in[t]\), consider
the bilinear form
\[
    [A]_{i,j}:U_i\times W_j\longrightarrow\Q,\qquad (u,w)\longmapsto uAw.
\]
Define \(A\sim A'\) if \(\Q[A]_{i,j}=\Q[A']_{i,j}\) for every \(i,j\).
Thus on each component pair the two forms coincide up to a nonzero
scalar, which may depend on \(i,j\).

\begin{lemma}\label{LemmaSimIsActuallyACongruence}
    Let \(S\) be a matrix semigroup preserving \(\CForward\) on the right and \(\CBackward\) on the left. Then \(\sim\) is a congruence on \(S\).
\end{lemma}
\begin{proof}
    Let \(a\sim a'\), \(b\sim b'\), and fix \(i,j\). By Lemma~\ref{LemmaVectorSpaceIrreducible},
    there are \(i',j'\) with \(U_i a'\subseteq U_{i'}\) and \(bW_j\subseteq W_{j'}\).
    Choose \(\lambda,\nu\in\Q^\times\) with \([a]_{i,j'}=\lambda[a']_{i,j'}\)
    and \([b]_{i',j}=\nu[b']_{i',j}\). For \(u\in U_i\) and \(w\in W_j\), we have
    \[
        uab w=\lambda u a'(bw)=\lambda\nu (ua')b'w .
    \]
    Hence \(ab\sim a'b'\).
\end{proof}

We now state a Burnside-type theorem for the quotient \(\langle X\rangle/{\sim}\).

\begin{restatable}{theorem}{TheoremNameDoubleActionTorsionImpliesFinite} \label{TheoremDoubleActionTorsionImpliesFinite}
    Let \(X \subseteq \mat_d(\Q)\) be finite, acting on the invariant unions \(\CForward, \CBackward\). 
    Then \(\langle X\rangle/{\sim}\) is torsion if and only if it is finite.
\end{restatable}

Since finiteness trivially implies torsion, we focus in the rest of
this section on proving the other direction. 

\subsection{Stable subsemigroups and their action on components}

\begin{theorem}[{\cite[Theorem~1]{OurBurnside2026}}] \label{TheoremCongruenceStuff}
    Let \(X \subseteq \mat_d(\Q)\) be finite, and \(\sim\) a congruence on \(\langle X \rangle\). Then \(\langle X \rangle/{\sim}\) is finite if and only if there exists \(N \ge 1\) such that \(|S/{\sim}| \leq N\) for every stable subsemigroup \(S \subseteq \langle X \rangle\).
\end{theorem}

By Theorem~\ref{TheoremCongruenceStuff}, it suffices to bound \(|S/{\sim}|\) uniformly over stable subsemigroups \(S\subseteq\langle X\rangle\). 
Fix such an \(S\), with elements having common image \(I\) and kernel \(K\). We first project the two families of subspaces using \(\Q^d=I\oplus K\). On the projected families the action of \(S\) induces permutations of the maximal components.

Let \(e\) be the projection of \(\Q^d\) onto \(I\) along \(K\). Each \(a\in S\) satisfies \(a=eae\), so
\[
    uaw=(ue)a(ew).
\]
The maps \(U_i\to U_i e\) and \(W_j\to eW_j\) are surjective. 
Thus, for $a,b\in S$, the respective bilinear forms induced by $a$ and $b$ are proportional on
\(U_i\times W_j\) if and only if they are proportional on \(U_i e\times eW_j\).
Restricting a projected row vector \(ue\in\Q^d\) to \(I\) identifies it with an element of the dual space \(I^*\).
Each projected column vector \(ew\in\Q^d\) lies in \(I\).
Let \(U'_1,\ldots,U'_{r'}\) and \(W'_1,\ldots,W'_{t'}\) be the distinct maximal members of the respective projected families.
It suffices to test \(\sim\) on their products, since each omitted pair is contained in a pair of maximal components.

\begin{lemma}\label{LemmaActionByPermutation}
    Every \(a\in S\) permutes the \(U'_i\) by right multiplication and the \(W'_j\) by left multiplication.
\end{lemma}
\begin{proof}
    If \(U_i a\subseteq U_k\), then \((U_i e)a=U_i a=(U_i a)e\subseteq U_k e\).
    Likewise, if \(a W_j\subseteq W_\ell\), then \(a(e W_j)=e(aW_j)\subseteq e W_\ell\).
    Thus each projected union is mapped into itself. On \(I\) and \(I^*\) these actions are invertible.
    For either union \(C\) and its corresponding linear automorphism \(g\), the descending chain
    \(C\supseteq gC\supseteq g^2 C\supseteq\cdots\) of closed sets stabilizes by Noetherianity.
    Applying an inverse power of \(g\) gives \(gC=C\). An automorphism of the union therefore permutes its maximal subspaces.
\end{proof}

Write \(U'_i a=U'_{\DeltaFW(a)(i)}\) and \(aW'_j=W'_{\DeltaBW(a)(j)}\).
The permutations $\DeltaFW(a)$ and $\DeltaBW(a)$ are uniquely determined, and multiplication gives
\[
    \DeltaFW(ab)=\DeltaFW(b)\circ\DeltaFW(a),\qquad
    \DeltaBW(ab)=\DeltaBW(a)\circ\DeltaBW(b).
\]

\subsection{A uniform bound on the stable quotients}
\label{SubsectionQuotientOnFullStableSemigroup}
\label{SubsectionQuotientForIdempotentMapping}

\paragraph{Elements fixing every component.}
Let \(S_{\id}\) consist of the matrices \(a\in S\) for which both 
associated permutations $\DeltaFW(a)$ and $\DeltaBW(a)$
are the identity.

For \(i\in[r']\), \(j\in[t']\), consider the quotient of column subspaces of \(I\subseteq\Q^d\) given by
\[
    E_{i,j}=W'_j/(W'_j\cap (U'_i)^\perp),\qquad
    (U'_i)^\perp=\{w\in I:uw=0\text{ for all }u\in U'_i\}.
\]
For \(a\in S_{\id}\), the equalities \(aW'_j=W'_j\) and \(U'_i a=U'_i\) show that 
both $W'_j$ and \(W'_j\cap (U'_i)^\perp\) are fixed by \(a\).  Hence 
\(a\) induces an automorphism \(a_{i,j}\) of \(E_{i,j}\).

\begin{lemma}\label{LemmaQuotientBySimViaQuotientSpace}
    For \(a,a'\in S_{\id}\), we have \(a\sim a'\) if and only if, for every \(i,j\), \(a_{i,j}=\lambda_{i,j}a'_{i,j}\) for some \(\lambda_{i,j}\in\Q^\times\).
\end{lemma}
\begin{proof}
    For a given pair \(i,j\), the identity \(uaw=\lambda ua'w\) on \(U'_i\times W'_j\)
    says precisely that \((a-\lambda a')W'_j\subseteq W'_j\cap (U'_i)^\perp\).
    This is equality up to \(\lambda\) on the quotient \(E_{i,j}\).
\end{proof}

To detect proportionality of bilinear forms, we use the action by conjugation on \(\End(E_{i,j})\).
Two automorphisms \(b,c\) of a nonzero space \(E\) induce the same conjugation if and only if
\(c^{-1}b\) commutes with every endomorphism of \(E\), that is, if and only if \(b\) is a scalar multiple of \(c\).
Indeed, in any basis of \(E\), a matrix commuting with every diagonal matrix unit \(E_{ii}\) is diagonal,
and commuting with every \(E_{ij}\) forces all its diagonal entries to be equal.
If \(E_{i,j}=0\), then \(W'_j\subseteq(U'_i)^\perp\).
Since every \(a\in S_{\id}\) preserves \(W'_j\), its bilinear form vanishes on
\(U'_i\times W'_j\), so this pair imposes no condition on \(\sim\).

\begin{lemma}\label{LemmaBoundOnQuotientOfSId}
    Suppose \(\langle X\rangle/{\sim}\) is torsion. Then
    \(|S_{\id}/{\sim}|\le (2d')!\), where \(d'=\sum_{i,j}(\dim E_{i,j})^2\le rt d^2\).
\end{lemma}
\begin{proof}
    If \(d'=0\), every \(E_{i,j}\) is zero, so \(S_{\id}/{\sim}\) has one equivalence class and
    the bound holds since \(0!=1\). Assume henceforth that \(d'>0\).

    For the linear space \(V:=\bigoplus_{i,j}\End(E_{i,j})\)
    we define a semigroup homomorphism \(\varphi: S_{\id} \to \mathrm{GL}(V)\).
    For \(a \in S_{\id}\), \(\varphi(a)\) acts on $V$
    by conjugation in each summand, that is, \(\varphi(a)\) is a direct sum of the maps
    \(b\mapsto a_{i,j} b a_{i,j}^{-1}\) on \(\mathrm{End}(E_{i,j})\). Then \(\varphi\) has  kernel congruence \(\sim\) by Lemma~\ref{LemmaQuotientBySimViaQuotientSpace}.
    Thus \(S_{\id}/{\sim}\) embeds in \(\GL_{d'}(\Q)\) as a torsion subsemigroup, and
    the bound from Section~\ref{SectionPreliminaries} applies.
\end{proof}

To complete the proof of Theorem~\ref{TheoremDoubleActionTorsionImpliesFinite}
we use the bound on \(|S_{\id}/{\sim}|\) to bound \(|S/{\sim}|\).

\begin{proof}[Proof of Theorem~\ref{TheoremDoubleActionTorsionImpliesFinite}]
    Suppose that \(\langle X\rangle/{\sim}\) is torsion, and fix a stable subsemigroup \(S\) as above.
    By Lemma~\ref{LemmaActionByPermutation}, there are at most \(r'!t'!\) pairs of induced permutations.
    Fix a pair of permutations \((f,g)\) induced by some element of \(S\).
    Let \(S_{f,g}=\{a\in S:\DeltaFW(a)=f,\ \DeltaBW(a)=g\}\) be the set of all elements inducing (f,g), and choose \(s\in S_{f,g}\).
    If \(q\ge1\) is a common multiple of the orders of \(f,g\), then \(c=s^{2q-1}\in S\)
    induces \(f^{-1},g^{-1}\). Hence \(ac\in S_{\id}\) for all \(a\in S_{f,g}\).

    Right multiplication by \(c\) induces an injection from the collection of equivalence classes of \(\sim\) that meet \(S_{f,g}\)
    into \(S_{\id}/{\sim}\). Indeed, \(a\sim b\) implies \(ac\sim bc\) by the congruence property.
    Conversely, on each \(U'_i\times W'_j\), proportionality of the forms for \(ac,bc\)
    says that the forms for \(a,b\) are proportional on \(U'_i\times cW'_j\).
    As \(j\) varies, \(cW'_j\) runs through every column component, proving \(a\sim b\).

    Summing the bound of Lemma~\ref{LemmaBoundOnQuotientOfSId} over the at most \(r'!t'!\) pairs of permutations \(f,g\) gives
    \[
        |S/{\sim}|\le r'!t'!(2d')!\le r!t!(2rt d^2)! .
    \]
    This bound is independent of \(S\), so Theorem~\ref{TheoremCongruenceStuff} gives finiteness.
    The converse follows since every finite semigroup is torsion.
\end{proof}

\section{Unambiguizability} \label{SectionUnambiguizability}

In this section we prove Theorem~\ref{TheoremUnambiguizable}, restated here for convenience.

\TheoremNameUnambiguizable*

We use the following form of P{\'o}lya's univariate theorem.

\begin{theorem}[{\cite{Polya1921}}]\label{TheoremPolyasOriginal}
    Let \(g:\N\to\Q\) be a unary rational P{\'o}lya series.
    There exist \(k\ge1\) and \(k_0\ge0\) such that
    \(n\mapsto g(k_0+r+nk)\) is geometric for every \(0\le r<k\).
\end{theorem}

\begin{proof}[Proof of Theorem~\ref{TheoremUnambiguizable}]
    We prove \((3)\Rightarrow(4)\) in Section~\ref{SectionUnambiguousTwoThree} and
    \((4)\Rightarrow(1)\) in Section~\ref{SubsectionUnambiguizableThreeImpliesOne}.
    For \((1)\Rightarrow(2)\), let \(\mathcal A\) be an unambiguous automaton recognizing \(f\).
    Every nonzero value of \(f\) is the weight of its unique accepting run and hence lies in the multiplicative subgroup of \(\Q^\times\) generated by the nonzero initial, transition and final weights of \(\mathcal A\).

    For \((2)\Rightarrow(3)\), fix a finitely generated multiplicative subgroup of
    \(\Q^\times\) containing the nonzero values of \(f\) and fix \(u,v,w \in \Sigma^* \).  This subgroup also contains all
    nonzero values of the unary rational series \(g:\N\to\Q\) given by \(g(n)=f(uv^nw)\),
    so we may apply Theorem~\ref{TheoremPolyasOriginal} to \(g\).
    We build an unambiguous unary automaton \(\mathcal B\) that recognizes $g$.
    For each residue \(0\le r<k\) such that the geometric progression \(n\mapsto g(k_0+r+nk)\) is not identically zero, \(\mathcal B\)
    contains a path of length \(k_0+r\) with unit initial weight and unit transition weights along the path. Its endpoint has
    final weight \(g(k_0+r)\).
    If the ratio of the geometric progression is \(\lambda\neq 0\), we attach a cycle of length \(k\) at the endpoint of path, giving 
    weight \(\lambda\) to one transition in the cycle and weight 1 to the rest.
    The exceptional nonzero values at lengths below \(k_0\) are realized by separate paths
    whose final weights are the prescribed values.
    The lengths accepted across different residue classes are disjoint, so the above yields an unambiguous automaton.
\end{proof}

\subsection{Proof that (3) implies (4) in Theorem~\ref{TheoremUnambiguizable}} \label{SectionUnambiguousTwoThree}

Assume that \(f|_{uv^*w}\) is unambiguizable for all \(u,v,w\in\Sigma^*\). We prove the identity
of Theorem~\ref{TheoremUnambiguizable}(4) with \(\omega=\omega_d=(2d^2)!\), where \(d\)
is the minimal dimension of \(f\). For the zero series all assertions are immediate, so we take \(d\ge1\).

\begin{lemma}\label{LemmaUnaryUnambiguizableAutomaton}
    Let \((\alpha',\{a\},\mu,\beta')\) be an unambiguizable automaton with \(d\ge1\) states.
    Then \(((\alpha')^\top,\beta')\in\mathrm{EP}(\mu(a)^{\omega_d})\).
\end{lemma}
\begin{proof}
    Write \(\omega=\omega_d\), and let \(\mathcal U\) be an equivalent unambiguous automaton
    with \(d_{\mathcal U}\) states. The sampled sequence
    \[
        b_n=(\alpha')^\top\mu(a)^{(n+1)\omega}\beta'
            =\mathcal U(a^{(n+1)\omega}),\qquad n\ge0,
    \]
    has a geometric subsequence on an arithmetic progression of indices. Indeed, if only finitely many
    terms are nonzero, a tail is identically zero. Otherwise choose \(k\ge\max(1,d_{\mathcal U})\)
    for which \(\mathcal U(a^{k\omega})\ne0\). On its accepting run, mark the states at
    positions \(0,\omega,\ldots,k\omega\). Two coincide, so the intervening segment is a loop
    of length \(q\omega\) for some \(q\ge1\). If its weight is \(\lambda\), repeating the loop
    \(m\) additional times gives an accepting run on \(a^{(k+mq)\omega}\). By unambiguity,
    \(b_{k-1+mq}=\lambda^m b_{k-1}\) for every \(m\ge0\).

    By Lemma~\ref{LemmaOmegathPowerImpliesNonDegenerate}, \((b_n)\) is strict and nondegenerate.
    Lemma~\ref{LemmaSubSequenceGeometricImpliesGeometric} now shows that the whole sequence is geometric.
\end{proof}

\begin{proof}[Proof of \((3)\Rightarrow(4)\) in Theorem~\ref{TheoremUnambiguizable}]
    Let \((\alpha,\Sigma,\mu,\beta)\) be a minimal automaton recognizing \(f\). For any \(u,v,w\in\Sigma^*\),
    the unary series \(f|_{uv^*w}\) has a \(d\)-state representation with initial row vector
    \(\alpha^\top\mu(u)\in\Q^d\), transition matrix \(\mu(v)\) and final column vector \(\mu(w)\beta\in\Q^d\).
    Lemma~\ref{LemmaUnaryUnambiguizableAutomaton} makes \(n\mapsto f(uv^{(n+1)\omega_d}w)\)
    geometric. Considering the first three terms of this sequence yields Item (4).
\end{proof}

\subsection{Proof that (4) implies (1) in Theorem~\ref{TheoremUnambiguizable}} \label{SubsectionUnambiguizableThreeImpliesOne}

Assume that for some \(m\ge1\) we have \(f(uv^m w)f(uv^{3m}w)=f(uv^{2m}w)^2\) for all \(u,v,w\in\Sigma^*\).
Let \((\alpha,\Sigma,\mu,\beta)\) be a minimal weighted automaton for \(f\), with transition monoid
\(M=\mu(\Sigma^*)\), left linear hull \(\CForward=\bigcup_{i=1}^r U_i\), and right linear hull
\(\CBackward=\bigcup_{j=1}^t W_j\). Consider the congruence \(\sim\) of Section~\ref{SectionDoubleAction}.

\begin{lemma}\label{LemmaUnambiguizableFiniteQuotient}
    \(M/{\sim}\) is finite.
\end{lemma}
\begin{proof}
    By Theorem~\ref{TheoremDoubleActionTorsionImpliesFinite}, applied to the finite generating set
    \(X:=\mu(\Sigma)\cup\{I_d\}\) of \(M\), it suffices to show that \(M/{\sim}\) is torsion.
    Fix an arbitrary \(B\in M\), and choose \(v\in\Sigma^*\)
    such that \(B=\mu(v)\). Let \(u,w\in\Sigma^*\) be arbitrary, and put
    \[
        x=\alpha^\top\mu(u),\qquad y=\mu(w)\beta.
    \]
    With the fixed exponent \(m\ge1\) from the hypothesis, define, for \(n\ge0\),
    \[
        t_n=x(B^m)^{n+1}y=f(uv^{(n+1)m}w).
    \]
    For each \(n\ge0\), apply the identity with \(uv^{nm}\) in place of \(u\),
    leaving \(v\) and \(w\) fixed. This gives \(t_nt_{n+2}=t_{n+1}^2\).
    Hence Lemma~\ref{LemmaGeometricSequenceViaFunctionalEquation} implies
    \((x,y)\in\mathrm{EP}(B^m)\). Since \(u,w\in\Sigma^*\) were arbitrary, we obtain
    \[
       (\alpha^\top M)\times(M\beta)\subseteq\mathrm{EP}(B^m).
    \]
    Lemma~\ref{LemmaUpdateProductToLinearClosure} extends this inclusion to
    \(\CForward\times\CBackward\). By Lemma~\ref{LemmaVectorSpaceTrick},
    on each \(U_i\times W_j\) all pairs have a common ratio \(\lambda_{i,j}\).
    In particular, \([B^{2m}]_{i,j}=\lambda_{i,j}[B^m]_{i,j}\) and
    \([B^{4m}]_{i,j}=\lambda_{i,j}^2[B^{2m}]_{i,j}\).
    If \(\lambda_{i,j}=0\), both \([B^{2m}]_{i,j}\) and \([B^{4m}]_{i,j}\) vanish.
    In this case \([B^m]_{i,j}\) may still be nonzero. Comparing the two
    vanishing forms lets us use \(1\) as the nonzero scalar required by \(\sim\).
    Thus \(B^{4m}\sim B^{2m}\) in every case, proving torsion.
\end{proof}

Using Lemma~\ref{LemmaUnambiguizableFiniteQuotient}, we construct an equivalent unambiguous automaton
\(\mathcal U\). Let \(A_1,\ldots,A_s\) be representatives of the equivalence classes of \(\sim\) in \(M\),
with \(A_{k_0}=I_d\) for some \(k_0\in[s]\). Choose \(i_0,j_0\) with
\(\alpha^\top\in U_{i_0}\) and \(\beta\in W_{j_0}\).
After a prefix \(z\) the automaton stores the index \(k\) with \(A_k\sim\mu(z)\).
To recover the scalar on \(U_{i_0}\times W_j\) appropriate to the unread suffix,
it also keeps a backward component index.

For each letter \(a\in\Sigma\) and \(j\in[t]\), choose one index \(\delta_a(j)\) satisfying
\(\mu(a)W_j\subseteq W_{\delta_a(j)}\). These choices are made for individual letters.
Set \(j(\varepsilon)=j_0\) and \(j(av)=\delta_a(j(v))\). Then
\(\mu(v)\beta\in W_{j(v)}\) for every suffix \(v\), even when components overlap.
At the cut \(w=zv\), the state is \((k,j(v))\), where \(A_k\sim\mu(z)\).
The states of \(\mathcal U\) are \([s]\times[t]\), with transitions
\[
    (k,j')\xrightarrow{a}(k',j)
    \quad\Longleftrightarrow\quad A_k\mu(a)\sim A_{k'}\ \text{ and }\ j'=\delta_a(j).
\]
Give this transition a weight \(c(k,a,j)\in\Q^\times\) satisfying
\[
    [A_k\mu(a)]_{i_0,j}=c(k,a,j)[A_{k'}]_{i_0,j}.
\]
Such a scalar exists by the choice of \(k'\). When both forms vanish, take \(c(k,a,j)=1\).
The initial weight is \(1\) at states \((k_0,j)\), and the final weight is
\(\alpha^\top A_k\beta\) at states \((k,j_0)\). All other boundary weights are zero.

\begin{lemma}\label{lem:quotient-realisation}
    The automaton \(\mathcal U\) is unambiguous and equivalent to \(\mathcal A=(\alpha,\Sigma,\mu,\beta)\).
\end{lemma}
\begin{proof}
    On a word \(w\), the first coordinates are uniquely determined forward from \(k_0\),
    and the second coordinates backward from \(j_0\). Thus there is a unique path
    with these boundary coordinates, and at most one accepting run.
    At a prefix \(z\) on this path, let \((k,j)\) be the current state and \(c_z\)
    the product of the transition weights so far. We claim that
    \[
       [\mu(z)]_{i_0,j}=c_z[A_k]_{i_0,j}.
    \]
    This holds at the empty prefix since \(A_{k_0}=I_d\) and \(c_\varepsilon=1\).
    For a transition \((k,j')\xrightarrow{a}(k',j)\), evaluate the identity for \(z\)
    at \(u\in U_{i_0}\) and \(\mu(a)y\in W_{j'}\), where \(y\in W_j\). This gives
    \[
       u\mu(za)y=c_z uA_k\mu(a)y=c_z c(k,a,j)uA_{k'}y,
    \]
    proving the claim for \(za\). At any cut \(w=zv\), evaluation at
    \((\alpha^\top,\mu(v)\beta)\) therefore gives \(f(w)=c_z\alpha^\top A_k\mu(v)\beta\).
    At the end of the word, evaluate at \((\alpha^\top,\beta)\).
    The path contributes \(c_w\alpha^\top A_k\beta=\alpha^\top\mu(w)\beta\), including
    when the final weight is zero.
\end{proof}

\section{Determinizability} \label{SectionDeterminizability}

In this section we prove Theorem~\ref{TheoremDeterminizable}, restated here for convenience.

\TheoremNameDeterminizable*

\subsection{Proof that (1) implies (2) in Theorem~\ref{TheoremDeterminizable}}

Let \(\mathcal A=(\alpha,\Sigma,\mu,\beta)\) be a minimal automaton recognizing \(f\),
with transition monoid \(M=\mu(\Sigma^*)\). The zero series satisfies the theorem,
so assume that the minimal dimension \(d\) is positive. For fixed \(u,v\), we seek
one ratio valid for every suffix \(w\). We obtain it by testing the eigenpair condition
against every final column. We first record how a
deterministic realization of \(f\) can be used for different final vectors.

\begin{lemma}\label{LemmaDeterminizableIndependentOfOutput}
    Let \(\mathcal A=(\alpha,\Sigma,\mu,\beta)\) be determinizable and
    \(\beta'\in\spn(M\beta)\). Then \((\alpha,\Sigma,\mu,\beta')\) is determinizable.
\end{lemma}
\begin{proof}
    Write \(\beta'=\sum_{k=1}^n c_k\mu(v_k)\beta\), and let
    \(\mathcal D=(\alpha_D,\Sigma,\mu_D,\beta_D)\) be a deterministic automaton equivalent to \(\mathcal A\).
    Replacing $\mathcal D$'s  final vector  by \(\sum_{k=1}^n c_k\mu_D(v_k)\beta_D\) preserves determinism.
    On every word \(z\), this modified automaton and \((\alpha,\Sigma,\mu,\beta')\)
    both have value \(\sum_{k=1}^n c_k f(zv_k)\).
\end{proof}

Suppose \(f\) is determinizable. By minimality, \(\spn(M\beta)=\Q^d\).
Fix words \(u,v\) and a column vector \(\beta'\in\Q^d\). By Lemma~\ref{LemmaDeterminizableIndependentOfOutput},
the series \(z\mapsto\alpha^\top\mu(z)\beta'\) has a deterministic realization.
Its restriction to \(uv^*\) also has a deterministic realization. Indeed, if the original deterministic realization has \(e\) states,
we read \(u\) to obtain an initial row vector in \(\Q^e\) with at most one nonzero entry, and use the matrix
for \(v\), which has at most one nonzero entry per row, as the unary transition.

The resulting unary series \(n\mapsto\alpha^\top\mu(u)\mu(v)^n\beta'\) also has the displayed
\(d\)-dimensional representation. By Lemma~\ref{LemmaUnaryUnambiguizableAutomaton},
\((\alpha^\top\mu(u),\beta')\in\mathrm{EP}(B)\), where \(B=\mu(v)^{\omega_d}\).
As \(\beta'\) was arbitrary, Lemma~\ref{LemmaEigenvectorCharacterizationUsingEigenpairs}
gives \(\alpha^\top\mu(u)B^2=\lambda\alpha^\top\mu(u)B\) for some \(\lambda=\lambda(u,v)\in\Q\),
including when \(\alpha^\top\mu(u)B=0\). Thus \(f(uv^{2\omega_d}w)=\lambda f(uv^{\omega_d}w)\)
for every suffix \(w\). Applying this with \(w\) and \(w'\) gives the identity in (2)
with the claimed uniform exponent.

\subsection{Proof that (2) implies (1) in Theorem~\ref{TheoremDeterminizable}}

Assume that the identity in (2) holds for some \(m\ge1\). Fix \(u,v\), write
\(B=\mu(v)^m\), \(p=\alpha^\top\mu(u)B\) and \(q=pB\). The identity says
\[
    (py)(qz)=(qy)(pz)\qquad\text{for all } y,z\in M\beta.
\]
Both sides are bilinear in \(y,z\). Since \(M\beta\) spans \(\Q^d\), the identity holds
for all column vectors \(y,z\in\Q^d\). If \(p=0\), then \(q=0\). Otherwise choose \(y\) with \(py=1\), so
\(q=(qy)p\). Thus in either case \(pB=\lambda p\) for some \(\lambda\in\Q\), and
hence \(\alpha^\top\mu(u)B^{n+1}z=\lambda^n pz\) for every \(n\ge0\)
and \(z\in\Q^d\). It follows that
\(\{\alpha^\top\mu(u)\}\times\Q^d\subseteq\mathrm{EP}(B)\).

We now repeat the construction of Section~\ref{SubsectionUnambiguizableThreeImpliesOne}
with \(\CForward=\mathrm{LC}(\alpha^\top M)=\bigcup_i U_i\) and a single backward component
\(\CBackward=W_1=\Q^d\), since the preceding inclusion holds for every column.
For this choice, \(A\sim A'\) means that on each \(U_i\times\Q^d\)
the forms induced by \(A\) and \(A'\) agree up to a nonzero scalar.
This can give a finer congruence, so we verify finiteness for this quotient.
Since \(u\) was arbitrary, Lemmas~\ref{LemmaUpdateProductToLinearClosure}
and~\ref{LemmaVectorSpaceTrick} give a common ratio on \(U_i\times W_1\) for each \(i\).
As in Lemma~\ref{LemmaUnambiguizableFiniteQuotient}, this gives \(B^4\sim B^2\), including
on components with ratio zero. Since \(B=\mu(v)^m\) and \(v\) was arbitrary,
every element of \(M/{\sim}\) has only finitely many distinct powers. The quotient is therefore finite by
Theorem~\ref{TheoremDoubleActionTorsionImpliesFinite}.

The construction of Lemma~\ref{lem:quotient-realisation} uses only invariance of the two unions,
the inclusions \(\alpha^\top\in U_{i_0}\), \(\beta\in W_{j_0}\), and finiteness of the quotient.
It therefore gives an equivalent automaton for these choices. With only one backward component,
there is a single initial state \((k_0,1)\), and each state \((k,1)\) and letter
\(a\) determine a unique successor \((k',1)\) with \(A_{k'}\sim A_k\mu(a)\).
The automaton is deterministic.

\section{PSPACE Algorithms} \label{SectionPSPACEAlgorithms}
To prove Corollary~\ref{CorollaryPSPACEAlgorithms}, we first show that if
either of the identities characterizing unambiguizability or
determinizability fails, then it fails on a tuple of words of bounded length.
We then guess each word letter by letter and verify the failure of the
identity using modular arithmetic.

\begin{lemma}\label{lem:witness}
  Let \(\mu:\Sigma^*\to\mat_d(\Q)\) be a monoid morphism and
  let \(P(X_1,\ldots,X_s)\) be a polynomial with rational coefficients in the entries of
  \(s\) square matrices, each of dimension \(d\).  Suppose that \(P\) has total degree at most \(L\) in the entries of each
  matrix separately. If \(P(\mu(w_1),\ldots,\mu(w_s))\ne0\) for some
  words $w_1,\ldots,w_s \in \Sigma^*$, then there is such a tuple with
  \(|w_i|<D:=(L+1)^{d^2}\) for all \(i\in\{1,\ldots,s\}\).
\end{lemma}
\begin{proof}
  Write \(\Q_L[X]\) for the vector space of polynomials of total degree at most \(L\)
  in the set of variables  \(X=(x_{ij})_{1\le i,j\le d}\). This space
  has a basis of  monomials \(h_1,\ldots,h_m\),
  where \(m=\binom{L+d^2}{d^2}\le D\). For a matrix \(A\), let
  \(\Phi(A)=(h_1(A),\ldots,h_m(A))\) be the row vector in \(\Q^m\) of monomial values.
  Since each monomial of \(P\) is a product of one such monomial in each matrix,
  there is a multilinear form \(\Psi:(\Q^m)^s\to\Q\) satisfying
  \begin{equation}\label{eq:multilinear}
      P(A_1,\ldots,A_s)=\Psi\bigl(\Phi(A_1),\ldots,\Phi(A_s)\bigr).
  \end{equation}

  For each letter \(a\in\Sigma\), substitution of \(X\mu(a)\) for
  \(X\) induces a linear map from \(\Q_L[X]\) to itself.
  Expanding \(h_j(X\mu(a))\) in the basis gives the \(j\)-th
  column of a matrix \(T_a\in\mat_m(\Q)\) satisfying \(\Phi(A\mu(a))=\Phi(A)T_a\)
  for all \(A\in\mat_d(\Q)\).
  Let \(V_n\) be the row subspace of \(\Q^m\) spanned by the vectors \(\Phi(\mu(w))\) for \(|w|\le n\). Then \(V_0\) has
  dimension one, since the constant monomial takes value one, and
  \(V_{n+1}=V_n+\sum_{a\in\Sigma}V_nT_a\) for all $n\in \mathbb N$. Once \(V_n=V_{n+1}\), this recurrence
  gives equality at all later indices. Every strict inclusion increases the dimension,
  so \(\Phi(\mu(w))\in V_{m-1}\) for every word \(w\), with \(m-1<D\).
  By multilinearity in~\eqref{eq:multilinear}, if \(P\) vanished on every tuple
  of these short words, it would vanish on every word tuple. This proves the claim.
\end{proof}

\begin{proof}[Proof of Corollary~\ref{CorollaryPSPACEAlgorithms}]
Let \(d\) be the number of states of the input automaton
\((\alpha,\Sigma,\mu,\beta)\), with its rational weights given in binary.
Write \(f\) for the series it recognizes. If \(d=0\), the series is zero and
both identities hold. Assume \(d\ge1\).
Set \(\omega=(2d^2)!\) and, for fixed \(u,v\), write
\(g_j(w)=f(uv^{j\omega}w)\). The two tests of interest are
\begin{align}
  g_1(w)g_3(w)&=g_2(w)^2 &&\text{for all }u,v,w\in\Sigma^*,
  \tag{U}\label{eq:pspace-unamb}\\
  g_1(w)g_2(w')&=g_2(w)g_1(w') &&\text{for all }u,v,w,w'\in\Sigma^*.
  \tag{D}\label{eq:pspace-det}
\end{align}
By Theorem~\ref{TheoremUnambiguizable}(4), \eqref{eq:pspace-unamb}
characterizes unambiguizability. By Theorem~\ref{TheoremDeterminizable}(2),
\eqref{eq:pspace-det} characterizes determinizability.
We remark that in both tests it is harmless to define $\omega$ based on the
dimension $d$ of the input automaton rather than the dimension $e$
of its minimal realization.  Indeed, the
exponent \(\omega_e=(2e^2)!\) divides \(\omega=(2d^2)!\).
Substituting \(v^{\omega/\omega_e}\) for \(v\) in the identity at
exponent \(\omega_e\) gives the identity at exponent \(\omega\).

Write \(U=\mu(u)\), \(V=\mu(v)\), \(W=\mu(w)\) and \(W'=\mu(w')\).
Since \(g_j(w)=\alpha^\top U V^{j\omega}W\beta\), the difference of
the two sides of the equation in either test is a polynomial of degree at most
\(4\omega\) in the entries of \(V\) and at most two in the entries of
each other matrix. By Lemma~\ref{lem:witness}, if either identity
fails, it fails on a tuple with every word shorter than
\(D=(4\omega+1)^{d^2}\).
Both \(\omega\) and \(D\) have bit length polynomial in the input
size, since \(\log_2\omega=O(d^2\log(d+1))\).

To check a guessed tuple, first clear denominators. Let \(C\) be the
product of the denominators in the input. Multiplying the initial and final
vectors and every letter matrix by \(C\) gives an integer automaton
with series \(\widehat f(z)=C^{|z|+2}f(z)\).
In each identity, the two factors on the left have the same combined
word length as the two on the right. Thus the scaling does not change 
the set of tuples that violate the identity.

Let \(H\) be the maximum of \(2\) and the absolute values of the
scaled entries. For a short tuple, every expanded word \(z=uv^{j\omega}x\)
occurring in either test, with suffix \(x=w\) or \(x=w'\), has length at most
\(K=(3\omega+2)D\), since \(j\le3\) and \(|u|,|v|,|x|<D\). Summing the run weights on \(z\)
gives \(\lvert\widehat f(z)\rvert\le(dH)^{K+2}\).  Hence the signed
integer difference \(Z\) of the two products satisfies
\[
  |Z|<2^B,\qquad B=2+2(K+2)\lceil\log_2(dH)\rceil .
\]
The integers \(C,H,K,B\) all have polynomial bit length.
If \(Z\ne0\), then it is nonzero modulo some \(q\), where  \(2\le q\le 2B\). Indeed,
\(\binom{2B}{B}\) is at least \(2^B\) and divides \(\lcm(1,\ldots,2B)\). To see the
divisibility, observe that for each prime \(p\) the exponent of \(p\) in
\(\binom{2B}{B}\) is the sum of
\(\lfloor 2B/p^i\rfloor-2\lfloor B/p^i\rfloor\) over \(i\ge1\).
Each summand is at most one and vanishes when \(p^i>2B\), so the exponent is
at most \(\lfloor\log_p(2B)\rfloor\), the exponent of \(p\) in the least common multiple.
If every such \(q\) divided \(Z\), their least common multiple would
divide \(Z\), contradicting \(0<|Z|<2^B\).

In summary, our procedure is as follows.  Guess \(q\) and a length in
\(\{0,\ldots,D-1\}\) for each word of the chosen test, either (U) or
(D). For each word, start with the identity matrix, guess its letters
one at a time and right-multiply by the
corresponding scaled letter matrix modulo \(q\). Compute the required
powers of the matrix for \(v\) by iterated squaring modulo \(q\), then
evaluate the two products using the scaled initial and final
vectors. Accept a counterexample exactly when the residues modulo
\(q\) differ. A nonzero residue certifies failure over \(\Q\), and the
above word-length and modulus bounds show that there is an accepting
guess whenever the identity fails. The procedure stores a constant
number of \(d\times d\) residue matrices and counters of polynomial
binary length. Thus failure of either identity is in nondeterministic
polynomial space. By Savitch's theorem, failure is decidable in \pspace.
Since deterministic polynomial space is closed under complement, both
decision problems are in \pspace.
\end{proof}

\bibliographystyle{IEEEtran}
\bibliography{biblio}

\end{document}